\documentclass[12pt,letterpaper]{article}
\usepackage[margin=0.92in,headheight=15pt,headsep=18pt,footskip=28pt]{geometry}
\usepackage{amsmath,booktabs,xcolor,graphicx,fancyhdr}
\definecolor{ink}{HTML}{17324B}
\definecolor{teal}{HTML}{00675F}
\definecolor{pale}{HTML}{E9F3F1}
\definecolor{mid}{HTML}{4C6477}
\definecolor{rust}{HTML}{9D3E23}
\usepackage[colorlinks=true,urlcolor=teal,citecolor=teal,linkcolor=ink]{hyperref}
\hypersetup{pdfauthor={Hanqing Yu, Jiaqi Yang, Si Wu, Feng Li, Xiuzhen Cheng, Pengfei Hu, Yongbo Yu},pdftitle={When Can a Screen Assistant Act? Scheduling Visual Checks and Report Edits on One GPU}}
\newcommand{\sect}[1]{\par\medskip{\Large\bfseries\color{ink}#1}\par\smallskip}
\newcommand{\lead}[1]{\textbf{\color{teal}#1}\enspace}
\newcommand{\capline}[1]{{\small\color{mid}#1\par}}
\newcommand{\boxnote}[1]{\par\smallskip\noindent\begingroup\setlength{\fboxsep}{10pt}\colorbox{pale}{\parbox{\dimexpr\linewidth-2\fboxsep\relax}{#1}}\endgroup\par\smallskip}
\newcommand{\arx}[1]{\href{https://arxiv.org/abs/#1}{arXiv:#1}}

\begin{document}
\fontsize{10.95}{13.2}\selectfont
\renewcommand{\small}{\fontsize{9.5}{11.5}\selectfont}
{\fontsize{24}{27}\selectfont\color{ink}\bfseries When Can a Screen Assistant Act?\par}
{\Large\color{ink}Scheduling Visual Checks and Report Edits on One GPU\par}
\vspace{5pt}
{\fontsize{10.95}{14}\selectfont\color{ink} Hanqing~Yu, Jiaqi~Yang, Si~Wu, Feng~Li, Xiuzhen~Cheng, Pengfei~Hu, Yongbo~Yu}\par
\vspace{3pt}
\hrule
\medskip
\lead{Abstract} An assistant that monitors a screen while drafting a report can send an alert as soon as it reads an update. Editing that report may also require the target row. We compare schedules on one NVIDIA L20 using MiniCPM-o 4.5 in 448 runs over 48 synthetic clips. With advance notice and a fixed draft, ordinary dependency scheduling reduced median edit delay from 359 to 78 ms. Reserving time for incoming frames saved a further 6.7 ms in paired comparisons. The larger cost appeared in the writing stream. In a separate 16-clip test with greedy template generation, alternating background work reduced the median longest writing gap from 432 to 104 ms while median edit delay remained near 80 ms. The slowest unrelated card took longer to read in all 16 pairs. This controlled study measures an application with known panel identifiers and a versioned editor.

\sect{1 \quad The same update can require different work}
Consider an assistant writing a release report as a dashboard cycles through planned and observed switch settings. A user wants the status of the West region. A notification can go out once both values are known. Replacing the pending entry in a report also requires the writer to have created a stable West row. Processing every incoming frame immediately can delay that row. Waiting for the whole document would introduce an unnecessary dependency in either case.

\boxnote{\textbf{One event, two actions.}\quad Let $t_0$ be the arrival of the target live card, $t_v$ the time both values have been read and compared after the request, and $t_r$ the time the writer seals the target row. Ignoring a small database cost, the earliest feasible delays under a given schedule are
\[
  L_{\rm alert}=t_v-t_0,\qquad
  L_{\rm edit}=\max(t_v,t_r)-t_0 .
\]
Moving a visual check earlier can hurt an edit if it delays the row that the edit needs.}
We study an application that accepts new screen inputs while an output stream is active. The streams share one set of model weights and alternate at operator boundaries. They have separate inference states. The experiment isolates this resource conflict from training, audio playback, and native conversational turn management.

\lead{Question} How much does a standard dependency scheduler recover, and what additional benefit comes from leaving room for the next input? We measure both the time to an externally checked action and the time to finish all outstanding work. Our unit of comparison is a matched screen sequence. Repeated schedules on the same input do not count as independent tasks.

\newpage
\sect{2 \quad Workload and scheduling rules}
\lead{Inputs} Each clip has four PLAN cards followed by four LIVE cards, one per region in each phase. The application exposes a region identifier and phase when a card arrives. The switch value is visible only in the image. We render two dashboard layouts at $448\times448$ pixels. Across 16 clips, we fully cross the target row with its position in the LIVE sequence. The four possible pairs of switch values occur four times each. Other fields and presentation order vary by seed.

The target is named either at the start or when its LIVE card arrives. Before late disclosure, the scheduler has no target. Even for a known region, it has no access to the future card order or values. Each policy eventually processes all eight cards and the complete report. No input is dropped. The scheduler never reads a future model completion time.

\lead{Operators} We run MiniCPM-o 4.5~\cite{minicpm} in BF16 with PyTorch scaled dot-product attention on one NVIDIA L20. A card costs two non-preemptible operations. The first encodes 64 visual tokens, and the second answers two masked, closed-set questions about region and switch value. Only the switch prediction enters the comparison. The application key routes the card. The text operation advances the writer's KV cache by one token. A host clock and device synchronization delimit each operation. We exclude model loading, prompt initialization and image synthesis.

\lead{Action sink} A versioned SQLite in-memory document receives token appends. An edit replaces the complete pending row only if its text and version still match. A notification goes into a separate table. We stop the action timer after reading back the submitted value. We then finish all work and check the entire document, including untouched rows. The writer continues its own draft state after an edit. It does not consume the replacement text.

\lead{Policies} Every policy submits immediately when its requirements hold. The screen-first policy serves the oldest waiting card before writing. The share policy compares cumulative text progress with twice the number of completed card reads and favors text when behind. The dependency policy (DAG, for directed acyclic graph) serves ready target-card work first, then any text needed to seal the target row, then screen-first background work. A notification has no required text.

\boxnote{\textbf{Guard rule.}\quad Apply DAG priorities. Only while the target is known and its LIVE card is outstanding, consider a background job $j$ against the next nominal input time $a$. Start it at time $t$ if
\[
                   1.05\,\widehat c_j \le a-t.
\]
Try the oldest card operation, then a text step. If neither fits, wait for the next input. Priority work is never held back.}
Each cost starts at the median of five warm measurements after two discarded calls. After each operation of that type, $\widehat c_j\gets0.8\,\widehat c_j+0.2\,c_j$. The margin is a fixed heuristic. There is no deadline guarantee. With late disclosure the guard and DAG make the same scheduling decisions for the same timing state.

\newpage
\sect{3 \quad What ordinary priority already buys}
We first present one card every 100 ms. The 27-token template is teacher-forced, with full token forward passes and output projection. Rows seal after tokens 5, 10, 15 and 20. We randomize clip, condition and policy order and run every cell once. All 256 submissions matched the expected region, both switch values and their comparison. All final document checks passed. These are repeated measurements on 16 synthetic clips.

\begin{center}
\small
\begin{tabular*}{\linewidth}{@{\extracolsep{\fill}}llrrrr@{}}
\toprule
Disclosure & Action & Screen first & Share & DAG & DAG + guard\\
\midrule
Start & Alert & 78.5 & 219.9 & 79.8 & 65.0\\
Start & Edit & 359.0 & 285.6 & 78.2 & 66.9\\
At LIVE & Alert & 74.9 & 215.4 & 78.3 & 79.6\\
At LIVE & Edit & 356.9 & 274.2 & 263.6 & 266.8\\
\bottomrule
\end{tabular*}
\end{center}
\capline{\textbf{Table 1.} Median delay from the target LIVE release to the checked action in ms, 16 clips per cell. A late request arrives with that release. Differences below use within-clip subtraction before taking the median.}

\lead{Where time went} For a known edit, DAG beat screen first on 15 of 16 clips. The paired median saving was 284.9 ms. The median time to a visual decision barely changed (74.1 vs.\ 74.2 ms). The median interval from decision to write fell from 275.3 to 0.1 ms. For rows 1--2 the paired saving was 46.5 ms, compared with 381.0 ms for rows 3--4. Each subgroup has eight clips. For late edits the paired saving fell to 59.6 ms. With an early notification, DAG was faster in just seven clips.

\noindent\includegraphics[width=\linewidth]{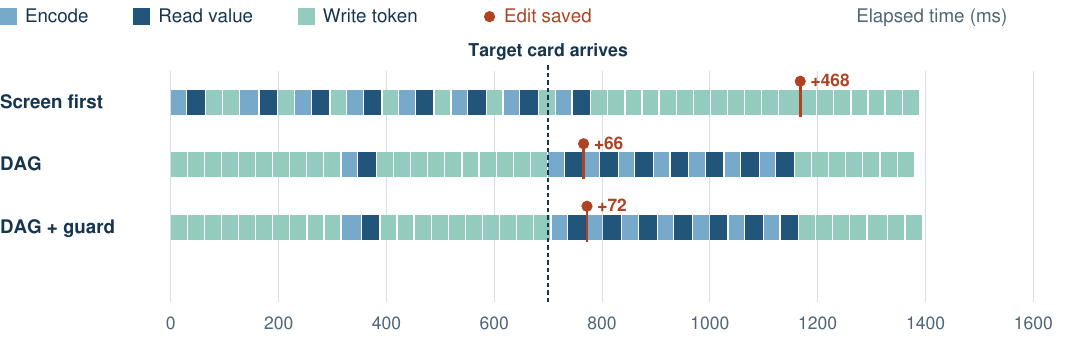}
\capline{\textbf{Figure 1.} Fourth row, last LIVE card, fixed template (clip 15). Labels are delays from the dashed line in ms. DAG accelerates the edit by producing the row early. A burst of deferred screen work then interrupts writing. The guard loses to DAG on this clip.}

\lead{What the guard adds} For early alerts, the median queue before visual encoding fell from 15.2 to 0.1 ms. The paired action gain was 13.8 ms (15/16 faster), at a paired cost of 38.4 ms to finish all work. The median intentional idle time was 36.8 ms. Edits saved 6.7 ms (11/16 faster) at a cost of 18.0 ms. Their 90th percentile stayed near 262 ms. For late alerts and edits, paired gains were $-1.5$ and $-1.6$ ms, respectively, consistent with run variability when the rule cannot fire.

\newpage
\sect{4 \quad Greedy writing and irregular inputs}
The first experiment fixes both text and timing. This can make the same operator boundaries recur at each release. We repeat the early-disclosure test on 16 new clips, changing the presentation order and card content. After the first frame, each release is displaced independently by a seeded offset drawn uniformly from $[-12,12]$ ms about the nominal 100 ms grid. The guard sees the nominal grid only. A wait ends when the input actually arrives.

We ask the model to copy a five-line report template. At each step the highest-scoring token is emitted and fed back to the model. A line break seals a region. We normalize the trailing newline on the final footer and stop when the template is complete. The generated sequence was identical across all 128 runs. This tests autoregressive execution under a tightly constrained prompt. It provides no evidence about open-ended writing quality.

\lead{Can we reserve less?} All PLAN cards precede the first LIVE card. A guard that runs throughout the PLAN phase can pay for idle time even when the trigger cannot arrive. We add a phase-aware variant that starts the guard only upon arrival of the fourth PLAN card. This uses the protocol order, without knowing which of the four LIVE cards is the target.

\begin{center}\small
\begin{tabular*}{\linewidth}{@{\extracolsep{\fill}}llrrrr@{}}
\toprule
Action & Policy & Delay & P90 delay & Longest gap & All work\\
\midrule
Alert & Screen first & 89.1 & 94.2 & 104.2 & 1394.0\\
 & DAG & 89.8 & 96.0 & 104.2 & 1397.5\\
 & DAG + guard & 65.2 & 65.9 & 297.2 & 1484.9\\
 & DAG + phase guard & 65.6 & 67.5 & 236.5 & 1437.2\\
\midrule
Edit & Screen first & 379.9 & 671.7 & 103.4 & 1394.6\\
 & DAG & 91.9 & 269.5 & 427.5 & 1398.8\\
 & DAG + guard & 68.0 & 269.6 & 499.2 & 1408.2\\
 & DAG + phase guard & 69.1 & 264.9 & 487.2 & 1405.7\\
\bottomrule
\end{tabular*}
\end{center}
\capline{\textbf{Table 2.} Greedy template generation with irregular arrivals. Values are medians in ms except for the nearest-rank 90th percentile. Longest gap is the median of each run's largest interval between consecutive text tokens. All work is measured from session start. All submissions and final document checks passed.}

\lead{Alert latency} Both guards beat DAG on all 16 alerts. For the phase guard the paired median saving was 23.9 ms, while the median of the 16 paired increases in overall time was 34.7 ms. For the full guard the corresponding values were 25.0 and 91.7 ms. A card's encoding and readout together take about 65 ms here. Both variants mostly remove the queue in front of that service time.

\lead{Editing and writing compete} DAG again advanced the edit, beating screen first on 13 clips and saving a paired median of 292.5 ms. Adding the full guard saved another 12.7 ms on the paired median but left the 90th percentile almost unchanged. More importantly, the longest writing gap reached nearly half a second. A scheduler focused only on action time would miss this interruption.

\newpage
\sect{5 \quad Can writing resume smoothly?}
This exploratory test was added after observing the long gaps in Section 3. We use 16 further clips with the greedy writer and irregular arrivals. We consider only edits requested at session start. Across 64 runs we independently switch on two rules. The first gives priority to ready target cards and the missing row. The second inserts a text step after one visual operation whenever both streams have work and no higher-priority job intervenes. In the combined policy, alternation applies only to the remaining work. None of these four policies uses a guard.

\begin{center}\small
\begin{tabular*}{\linewidth}{@{\extracolsep{\fill}}lrrrrr@{}}
\toprule
Policy & Edit & P90 edit & Longest gap & Slowest other card & All work\\
\midrule
Screen first & 367.3 & 687.3 & 161.4 & 94.9 & 1400.8\\
Alternate & 309.4 & 673.8 & 70.2 & 313.1 & 1401.0\\
DAG & 85.5 & 293.0 & 431.8 & 505.9 & 1401.1\\
DAG + alternate & 81.4 & 279.2 & 104.2 & 695.5 & 1400.1\\
\bottomrule
\end{tabular*}
\end{center}
\capline{\textbf{Table 3.} Median times in ms, except P90. For each run we also measure the largest delay from arrival to readout across the six cards outside the target region. This catches costs hidden by the overall completion time.}

\lead{All 16 clips expose the same tradeoff} Relative to DAG, adding alternation shortened the longest writing gap in every pair (median reduction 332.0 ms). The slowest unrelated card took longer in every pair (median increase 116.7 ms). The paired median edit saving was only 1.5 ms, with five edits slower by up to 6.3 ms. The median change in total time was below 1 ms in magnitude. All 64 edits were correct.

Plain alternation alone gave the smallest writing gaps. It also delayed the target read. With priority restored, edits were faster on all 16 clips, by a paired median of 238.6 ms. Alternation and prioritization address different costs.

\noindent\includegraphics[width=\linewidth]{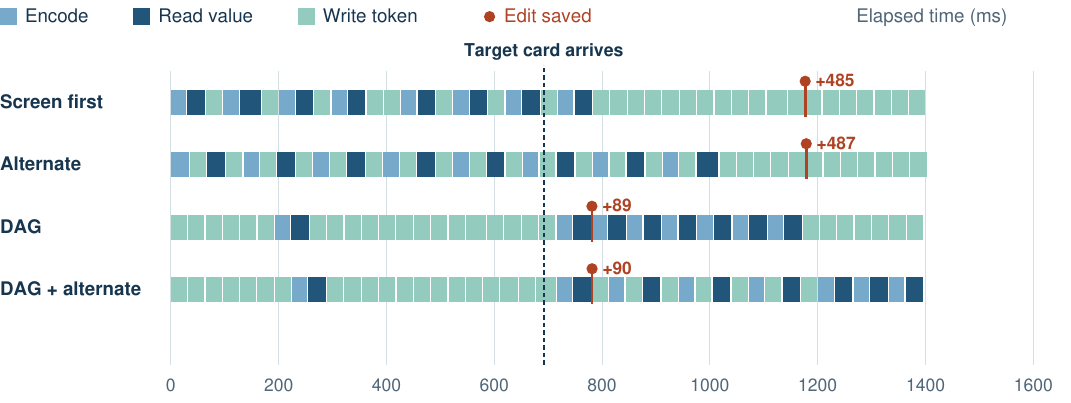}
\capline{\textbf{Figure 2.} The same fourth-row, final-card configuration as Figure 1, with a new input and the greedy writer (clip 47). Each row is a measured run. The first two schedules give no priority to action prerequisites.}

\lead{Implications} A named edit and a continuously visible draft can both be served promptly when other cards tolerate delay. If a user may suddenly ask about a different region, deferring its read creates a liability. The next test should change the target mid-write and measure the delay to the second correct action. A first-action timing result cannot establish responsiveness to a subsequent interruption.
\newpage
\sect{6 \quad Scope and relation to earlier work}
\lead{Prior scheduling work} Teola~\cite{teola} exposes fine-grained dependencies in language-model applications. DATS~\cite{dats} reserves resources for a usable action prefix and considers remaining work under slack. ReFrame~\cite{reframe} uses released intervals for other workers in duplex speech. Zou et al.~\cite{mobile} condition on-device visual budgets and launch times on remaining time and language-model interference. These precedents cover the scheduling ingredients. Our experiment holds the total screen workload fixed and changes which visible output must exist before the same evidence can be acted on.

\lead{Duplex interaction} UniVIA~\cite{univia} separates ongoing perception and answer generation with shared weights and forked state. DuplexGUI~\cite{gui} distinguishes an interaction decision from its execution. Our narrower question concerns how a single resource serves a row writer and a visual reader. We do not implement their systems or infer the internal scheduling of commercial assistants. The benchmark uses unmodified cache semantics. No result here establishes a KV compression or cache-splicing advantage.

\lead{Limits} The application provides reliable routing metadata. A generic screenshot may require an additional detector or an OCR pass, and a specialized reader may cost much less than the model used here. No session changes its target after disclosure. We cannot infer how well this approach handles a moving selection, conflicting edits, or stale state. The editor allows a row write only after its creation. A different application could reserve slots or buffer a future write. This would change the dependency itself.

\lead{Reproducibility} Our scripts generate every screen from seeds, log each operation, and recompute the tables from raw traces. The experiments use Python 3.12.3, PyTorch 2.13.0 with CUDA 13.0 and Transformers 4.51.0. The vision and language modules are enabled. Audio and speech synthesis are disabled. AI assistance was used to implement the harness, analyze logs, and draft this text.

\end{document}